\pdfoutput=1
\documentclass[10pt,twocolumn,letterpaper]{article}

\usepackage[pagenumbers]{cvpr}
\usepackage{amsmath,amssymb}
\usepackage{booktabs}
\usepackage{graphicx}
\usepackage{tabularx}
\usepackage{array}

\newcolumntype{Y}{>{\raggedright\arraybackslash}X}

\usepackage{placeins}

\definecolor{cvprblue}{rgb}{0.21,0.49,0.74}
\usepackage[pagebackref,breaklinks,colorlinks,allcolors=cvprblue]{hyperref}

\def\confName{CVPR}
\def\confYear{2027}

\title{Beyond Visual Denoising:\\[4pt]A Physiology-Grounded Benchmark for Low-Count Dynamic SPECT}
\author{
Yifei Zhang$^{1}$ \quad
Yufan Gu$^{2}$ \quad
Yaotian Yang$^{3}$ \quad
Dandan Zhang$^{1}$\\
Wei Fang$^{2}$ \quad
Hui Liu$^{4}$ \quad
Lei Wang$^{2}$ \quad
Jing Wu$^{1}$\\[5pt]
{\small
$^{1}$Center for Advanced Quantum Studies and Department of Physics, Beijing Normal University, Beijing, China
}\\
{\small
$^{2}$Department of Nuclear Medicine, Fuwai Hospital, Chinese Academy of Medical Sciences
}\\[-1pt]
{\small
\hspace{12pt}\& Peking Union Medical College / National Center for Cardiovascular Diseases, Beijing, China
}\\
{\small
$^{3}$Department of Chemical Engineering, Tsinghua University, Beijing, China
}\\
{\small
$^{4}$Department of Engineering Physics, Tsinghua University, Beijing, China
}
}

\begin{document}
\maketitle
\begin{abstract}
Low-count dynamic single-photon emission computed tomography (SPECT) denoising is usually optimized for image similarity, although its downstream purpose is often quantitative physiology. We introduce DynaSPECT-Bench, a reproducible benchmark containing 200 synthetic identities, paired rest (REST) and pharmacologic-stress (STRESS) sessions, 22 dynamic frames, and four count ratios. Anatomy and kinetics are sampled independently, and all count levels pass through a fixed projection--reconstruction chain. Seven published restoration architectures are retrained from scratch on the synthetic training split and evaluated on 20 synthetic test identities and previously reported aggregate results from eight independent real identities. The best models reduced pooled image normalized mean-square error (NMSE) by \textbf{more than 50\%} in both domains, yet the unprocessed low-count baseline (B0) outperformed every network on the real image-derived myocardial time--activity curve (TAC), \ensuremath{\widehat C_{\mathrm{myo}}}, and uptake parameter \ensuremath{K_1}. This exposes a quantitative blind spot: pixelwise denoising can disrupt regional noise cancellation and oversmooth early dynamics. Model ordering was identical for \ensuremath{\widehat C_{\mathrm{myo}}} (Spearman \textbf{1.000}, Kendall 1.000, 21/21 concordant model pairs) and strongly consistent for the efflux rate constant \ensuremath{k_2} (Spearman \textbf{0.821}, Kendall 0.619, 17/21 concordant model pairs), whereas \ensuremath{K_1} transfer was weak (Spearman \textbf{-0.143}, Kendall -0.048, 10/21 concordant model pairs). The discrepancy was mainly associated with the early blood-pool input function, \ensuremath{C_P}. Error analyses implicated patient-specific attenuation and scatter, residual correction errors, and nonlinear maximum-likelihood expectation-maximization (MLEM) reconstruction as major contributors to a more complex and variable real-data noise distribution. DynaSPECT-Bench supports comparative claims about myocardial \ensuremath{\widehat C_{\mathrm{myo}}} and \ensuremath{k_2} behavior and identifies the conditions under which \ensuremath{K_1}-based conclusions require real validation.
\end{abstract}

\vspace{-4pt}
\section{Introduction}
\label{sec:introduction}
\vspace{-2pt}

Medical-imaging benchmarks are costly to acquire, annotate, quality control, and share, especially when they contain dynamic images and physiological labels. Each examination also requires consistent acquisition and legal permission for reuse. Synthetic data can complement real evaluation with exact regional labels, controlled interventions, and repeatable acquisitions. BrainWeb, Virtual Imaging Clinical Trials for Regulatory Evaluation (VICTRE), and the extended cardiac-torso (XCAT) phantom~\cite{aubert2006brainweb,badano2018victre,segars2010xcat} illustrate the value of controlled digital cohorts. We introduce DynaSPECT-Bench for low-count dynamic cardiac single-photon emission computed tomography (SPECT) restoration.

SPECT reconstructs detected gamma events from an injected radiotracer into a three-dimensional activity image. Dynamic SPECT repeats this reconstruction over short time frames to measure tracer delivery, tissue uptake, and washout~\cite{gullberg2010dynamic}. Early frames use short acquisition durations to capture the rapid TAC peak, resulting in fewer detected events and higher noise.

Quantification links images to physiology. The left-ventricular blood pool provides the input function \ensuremath{C_P}(t), and \ensuremath{C_T}(t) denotes the latent tissue concentration. When tracer kinetics follow a one-tissue compartment model (1T), their exchange follows $\frac{dC_T(t)}{dt}=K_1C_P(t)-k_2C_T(t)$, while the measured myocardial TAC is $C_{\mathrm{myo}}(t)=(1-v_B)C_T(t)+v_BC_P(t)$. Joint fitting estimates the influx rate constant \ensuremath{K_1}, efflux rate constant \ensuremath{k_2}, and blood-volume/spill-in fraction \ensuremath{v_B}~\cite{gullberg2010dynamic,shrestha2017mbf}. After accounting for tracer extraction, \ensuremath{K_1} serves as a surrogate for myocardial blood flow. Small changes in the curves' relative scale, early integral, peak shape, or timing can change these estimates.

Paired rest and stress measurements support estimates of flow reserve. Regional deficits can accompany obstructive coronary artery disease, while globally reduced reserve can indicate diffuse disease or coronary microvascular dysfunction~\cite{feher2017microvascular}. These physiological endpoints differ from image-quality scores. A denoising network may improve visual quality yet alter a few early blood-pool samples enough to change the fitted uptake rate.

The real acquisitions use $^{99\mathrm{m}}$Tc-4BOH, a myocardial perfusion tracer with rapid cardiac uptake and favorable early heart-to-liver behavior~\cite{gu2025fourboh}. A dynamic SPECT study found the one-tissue compartment model more reliable for \ensuremath{K_1} estimation than two-tissue alternatives and reported strong agreement between shortened and full acquisitions~\cite{zhang2026pharmacokinetic}. The study contains 37 de-identified identities: 29 provide aggregate development statistics and eight form an independent evaluation set. The benchmark contains four count levels and tests preservation of early blood-pool activity, later myocardial uptake, and fitted physiology across unequal frame durations.

Most denoising networks optimize pixelwise or perceptual losses without modeling the complete \ensuremath{C_P}-\ensuremath{C_{\mathrm{myo}}}-parameter chain. Noise suppression can alter the statistical cancellation produced by regional averaging or introduce temporal bias, so lower image error does not guarantee preservation of a TAC or kinetic parameter. Simulation provides controlled anatomy, kinetics, and count statistics for paired experiments.

Our benchmark asks whether models ranked by preservation of the image-derived myocardial TAC \ensuremath{\widehat C_{\mathrm{myo}}}, \ensuremath{K_1}, or \ensuremath{k_2} on synthetic images retain the same ordering on independently reconstructed real low-count data. This rank-transfer test evaluates whether synthetic data support the same model-selection decision as real data.

\begin{figure*}[t]
  \centering
  \includegraphics[width=0.98\textwidth]{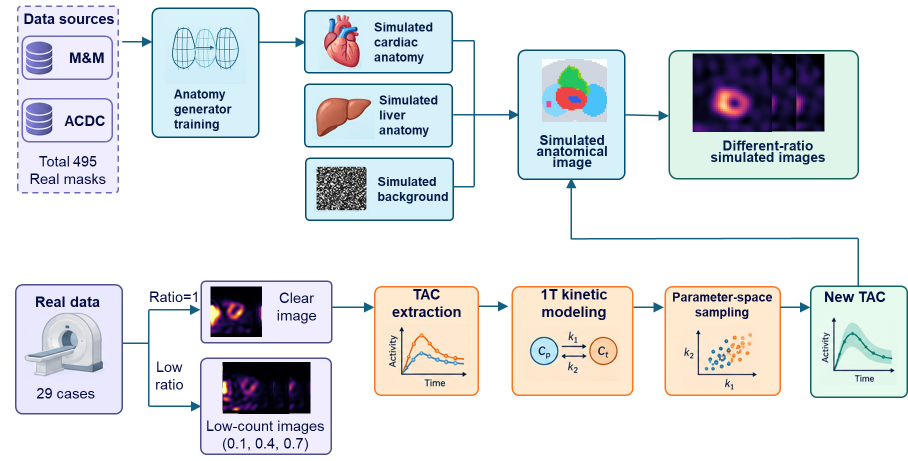}
  \caption{\textbf{DynaSPECT-Bench workflow.} Public cardiac labels define a quality-controlled shape prior, while aggregate development measurements of \ensuremath{C_P} and \ensuremath{C_{\mathrm{myo}}} define physiological sampling. Sampled TACs are assigned to synthetic cardiac, hepatic, and nuisance anatomy, projected with the fixed system matrix, independently Poisson sampled at four count ratios, and reconstructed with the same maximum-likelihood expectation-maximization (MLEM) and filtering chain. Models are evaluated by image, TAC, and kinetic preservation.}
  \label{fig:workflow}
  \vspace{1mm}
\end{figure*}

We combine public cardiac shape priors, aggregate kinetic sampling, projection-domain count degradation, and a fixed apparent-reference convention. Anatomy is independent of individual real kinetic records; paired rest (REST) and pharmacologic-stress (STRESS) physiology is sampled from an aggregate population model and converted into frame-integrated TACs. Seven published architectures use identical identity-level splits and physiology-based checkpoint selection. Real data contribute to aggregate calibration, independent evaluation, and labeled development analyses. \Cref{fig:workflow} summarizes generation and evaluation.

\textbf{Our contributions are threefold:}

\begin{itemize}
  \setlength{\topsep}{0pt}
  \setlength{\itemsep}{0pt}
  \setlength{\parsep}{0pt}
  \setlength{\parskip}{0pt}
  \item A reproducible full-chain dynamic cardiac SPECT benchmark with 200 synthetic identities, paired REST/STRESS physiology, 22 unequal frames, four independently realized count levels, and identity-level separation.
  \item A controlled comparison of seven published spatial, volumetric, transformer, and temporal restoration architectures with joint evaluation of image, \ensuremath{C_P}, \ensuremath{C_{\mathrm{myo}}}, \ensuremath{K_1}, and \ensuremath{k_2} endpoints.
  \item A cross-domain rank evaluation showing that myocardial \ensuremath{C_{\mathrm{myo}}} and \ensuremath{k_2} conclusions transfer strongly, whereas \ensuremath{K_1} model selection does not; aggregate error analyses localize the remaining gap to early \ensuremath{C_P} and \ensuremath{C_P}/\ensuremath{C_{\mathrm{myo}}} coupling.
\end{itemize}
\vspace{-3pt}

\vspace{-2pt}
\section{Related work}
\label{sec:related-work}
\vspace{-2pt}

Synthetic medical images have long supplied labels and controlled perturbations that would be expensive or impossible to obtain in vivo. Monte Carlo toolkits such as Geant4 Application for Tomographic Emission (GATE) and SIMIND model photon transport and detector response for positron emission tomography (PET) and SPECT system design and reconstruction studies~\cite{jan2004gate,ljungberg1989simind}. In computed tomography (CT), the American Association of Physicists in Medicine Low Dose CT Grand Challenge used simulated dose reduction to compare denoising and reconstruction methods under a common reader task~\cite{mccollough2017ldct}, while SynthRAD2023 released paired multi-center magnetic resonance (MR)/cone-beam CT data and CT targets to benchmark synthetic-CT generation for radiotherapy~\cite{thummerer2023synthrad}. These examples show that simulated or synthesis-derived data can support algorithm development when the generation process, endpoint, and held-out evaluation are specified together.

Several public resources provide reusable simulated or parameterized medical images. BrainWeb offers controllable three-dimensional (3-D) MR simulations with tissue labels and configurable noise and intensity non-uniformity~\cite{aubert2006brainweb}. XCAT represents parameterized whole-body anatomy with cardiac and respiratory motion for CT, PET, and SPECT research~\cite{segars2010xcat}. VICTRE goes further toward a virtual clinical trial: 2,986 synthetic breast anatomies were imaged with simulated mammography and tomosynthesis systems to compare detection performance~\cite{badano2018victre}. SynthRAD provides paired inputs and synthetic-CT targets for a clinically defined downstream task~\cite{thummerer2023synthrad}. None of these resources supplies paired low/full-count dynamic cardiac SPECT sequences with TAC and compartment-model endpoints.

Among public nuclear-imaging resources, the PhysioNet myocardial perfusion SPECT database is static~\cite{calixto2025physionet}, while the Ultra-Low Dose PET Imaging Challenge Dataset (UDPET) targets low-dose PET restoration~\cite{xue2025udpet}. Classical emission-reconstruction models provide exact activity and a known forward operator~\cite{shepp1982mlem}, and partial-volume studies demonstrate why apparent regional concentration can differ from latent source activity~\cite{hoffman1979quantitation}. Benchmark validity nevertheless requires comparison with independently acquired real data.

\vspace{-2pt}
\section{Dynamic SPECT benchmark}
\label{sec:benchmark}
\vspace{-2pt}

\vspace{-2pt}
\subsection{Synthetic anatomical structure generation}
\label{sec:anatomy-generation}
\vspace{-2pt}

We learn the cardiac anatomical prior from the public Automated Cardiac Diagnosis Challenge (ACDC) and Multi-Centre, Multi-Vendor and Multi-Disease Cardiac Segmentation (M\&Ms) collections. ACDC is a short-axis cine-MR collection of 150 subjects with end-diastolic (ED) and end-systolic (ES) labels for the left-ventricular (LV) cavity, myocardium, and right-ventricular (RV) cavity~\cite{bernard2018acdc}. M\&Ms contains 375 multi-center, multi-vendor cine-MR studies with the same three cardiac structures~\cite{campello2021mms}. We harmonized the 150 ACDC and 345 M\&Ms studies to a common ontology---0 background, 1 LV cavity, 2 myocardium, and 3 RV cavity---and a common physical orientation. After rejecting incomplete or topologically invalid surface fits, the final shape prior contains \textbf{220 accepted public cases}.

During cardiac shape generation, LV endocardium, LV epicardium, and RV are represented by 642 fixed directions per surface, producing a 1,932-dimensional standardized descriptor for every accepted public case. The descriptor comprises the three-dimensional LV center, the three-dimensional RV center, and 642 radial distances for each of the LV endocardial, LV epicardial, and RV surfaces. The myocardium is the shell between the LV endocardial and epicardial surfaces. These three surfaces are generated jointly during the same interpolation, preserving plausible relative positions and shape relationships. The RV supports overall shape, relative-position, and quality-control constraints; no independent RV TAC is sampled because RV kinetics are outside the primary endpoints. A synthetic identity is generated by randomly selecting one accepted public anatomy as an anchor, selecting one of its five nearest neighbors in descriptor space, and drawing a convex mixing coefficient \ensuremath{\alpha} from U(0.05,0.95). If A and B denote the anchor and its neighbor, the new shape is (1-\ensuremath{\alpha})A + \ensuremath{\alpha} B, which places every sample between two similar real anatomies. Interpolation determines the local contour and base morphology, whereas global size, orientation, position, LV-cavity scale, and wall-thickness scale are sampled and calibrated separately against aggregate distributions estimated from the 29 real development identities. An explicit basal valve opening is formed in continuous space. The final anatomy is rasterized once to $70\times70\times50$ voxels at 4-mm isotropic spacing. Candidates with disconnected myocardium, invalid basal topology, excessive roughness, or implausible scale are rejected until 200 identities are accepted. REST and STRESS share the same public base mesh for one identity, so physiological phase cannot be inferred from a geometric change.

Liver, torso, and nuisance anatomy are generated to support the cardiac field of view without claiming patient-specific whole-body anatomy. The cardiac labels are embedded in a soft-tissue thoracoabdominal support containing low-uptake lung, kidney, spleen, stomach/bowel, and spine proxies. The liver is modeled separately because retained 4BOH activity can spill into the inferior myocardium. A complete asymmetric adult-scale liver is generated on an extended grid as connected right and left lobes with smooth low-frequency boundary variation. For each synthetic identity, liver size, lobe geometry, low-frequency boundary variation, rotation, and position are sampled anew; thus, while all livers follow the same generative rule of a dominant right lobe and smaller left lobe, their realized geometries differ across identities. The liver is placed by rigid rotation and translation subject to nonintersection with the heart and projection-coverage constraints. The visible liver is the overlap of the intact organ with the fixed SPECT field of view.

\vspace{-2pt}
\subsection{Paired synthetic time--activity curve generation}
\label{sec:paired-tac-generation}
\vspace{-2pt}

To assign physiologically plausible TACs, we use aggregate measurements from the 29-identity de-identified development cohort, with paired REST/STRESS acquisitions kept together. A supervised three-dimensional U-Net (3D U-Net) automatically segments the myocardium and blood pool; it was trained on manually delineated sessions. The resulting automatic LV and myocardium masks are used for all real-data TAC measurements. Robust separation of the LV input and myocardial tissue is important for reproducible myocardial blood-flow and flow-reserve quantification~\cite{liu2019tnmf,liu2021mbfseg}. For each frame, \ensuremath{\widehat C_P} is the mean activity in a connected central LV-core region selected by distance priority, and \ensuremath{\widehat C_{\mathrm{myo}}} is the mean over the automatic myocardium mask. A three-exponential model is fitted to \ensuremath{\widehat C_P}; the fitted input and measured \ensuremath{\widehat C_{\mathrm{myo}}} are used to estimate \ensuremath{K_1}, \ensuremath{k_2}, and \ensuremath{v_B}. During paired kinetic sampling, a development kinetic anchor is drawn independently of anatomy for each synthetic identity. A correlated perturbation based on the real-data population covariance is applied around the anchor and clipped to the 5th--95th percentile range. The 18-dimensional joint parameter space contains nine quantities for REST and nine paired quantities for STRESS: six three-exponential \ensuremath{C_P} amplitudes/decay constants plus \ensuremath{K_1}, \ensuremath{k_2}, and \ensuremath{v_B} in each phase. Sampling produces a continuous \ensuremath{C_P} for each phase. The one-tissue compartment forward model first computes the latent tissue state \ensuremath{C_T}, then forms the observable myocardial TAC \ensuremath{C_{\mathrm{myo}}=(1-v_B)C_T+v_BC_P}. REST and STRESS from one synthetic identity share anatomy but receive paired kinetics from the joint population model. For the liver, the 22-frame REST and 22-frame STRESS TACs from the real data are concatenated into a 44-dimensional log-TAC. The model first learns the population mean trend and its weak relationship to late myocardial activity, while six principal components represent coherent inter-identity curve variation. During generation, six component scores are sampled to produce a new paired REST/STRESS liver TAC, which is then constrained to the development framewise interquartile ranges and adjusted to a feasible late liver-to-myocardium ratio.

When assigning the sampled synthetic TACs to anatomical regions, every voxel in the complete LV cavity receives the sampled \ensuremath{C_P}, and every myocardial voxel receives the corresponding observable \ensuremath{C_{\mathrm{myo}}}. Within each frame, a single TAC value is assigned throughout the liver and multiplied by a fixed low-frequency spatial weight to introduce intrahepatic variation. Remaining background organs follow smooth delayed or scaled activity proxies, supplying nuisance anatomy without importing any real-image background.

\vspace{-2pt}
\subsection{Synthetic dynamic SPECT image generation}
\label{sec:synthetic-image-generation}
\vspace{-2pt}

Acquisition geometry follows the 4BOH cardiac protocol. The source clinical study used a GE Discovery NM 530c cardiac-dedicated cadmium-zinc-telluride (CZT) system and its study-specific injected-activity protocol~\cite{zhang2026pharmacokinetic}. The reconstructed field of view is $280\times280\times200$ mm ($70\times70\times50$ voxels at 4-mm isotropic spacing). Expected counts integrate activity concentration, voxel volume, system sensitivity, and actual frame duration.

\begin{figure*}[t]
  \centering
  \includegraphics[width=0.98\textwidth]{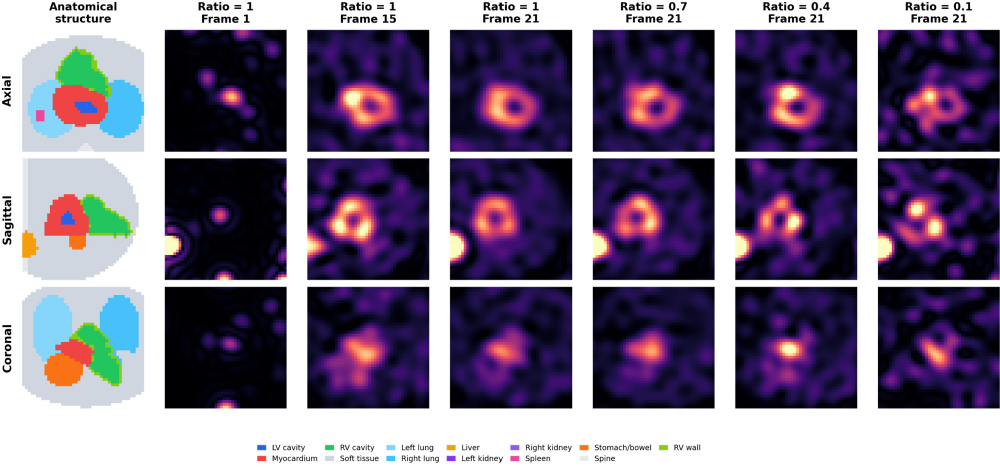}
  \caption{\textbf{Synthetic anatomy and count degradation.} Axial, sagittal, and coronal views show the generated anatomy and ratio=1 frames 1, 15, and 21; frame 21 is additionally compared at ratios 0.7, 0.4, and 0.1 under a fixed display range. All displayed volumes are synthetic.}
  \label{fig:synthetic-anatomy}
  \vspace{1mm}
\end{figure*}

The protocol contains 22 unequal frames: $10\times10$ s, $5\times20$ s, $6\times60$ s, and $1\times40$ s, for a total of 600 s. Four count conditions are generated in both the real and synthetic domains: ratio 1.0 and low-count ratios 0.7, 0.4, and 0.1. Real low-count sequences are generated by independent Bernoulli thinning of list-mode photon events and then passed through the same clinical reconstruction pathway as the corresponding full-count acquisition. That pathway includes attenuation correction~\cite{chang1978attenuation} and dual-energy-window (DEW) scatter correction, which estimates photopeak scatter from the measured lower-energy window~\cite{smith1994dew}. Images are then calibrated in becquerels per milliliter (Bq/mL). Poisson noise is applied in projection space: each bin is sampled independently with mean $0.20r\lambda$, where $\lambda$ is its noiseless expectation and $r\in\{1.0,0.7,0.4,0.1\}$ is the count ratio. The factor 0.20 was selected in a development-only calibration to align normalized framewise count profiles and regional coefficient-of-variation and signal-to-noise ratio (SNR) behavior with the clinical data. \Cref{fig:synthetic-anatomy} shows the generated anatomy and representative count-dependent reconstructions.

Reconstruction uses \textbf{40 MLEM iterations} with identical initialization and the fixed system matrix~\cite{shepp1982mlem}, followed by a seventh-order Butterworth filter with cutoff 0.148 cycles/voxel. The use of iterative emission reconstruction is consistent with the broader MLEM and ordered-subsets expectation-maximization (OSEM) framework~\cite{hudson1994osem}. Volumes are converted back to Bq/mL. The ratio=1 reconstruction is a full-count apparent reference under the same finite-resolution operator and still contains finite-count and resolution effects. The synthetic branch does not explicitly model patient-specific attenuation, scatter, motion, or correction residuals; these effects remain potential sources of cross-domain error analyzed in \cref{sec:error-analysis}.

\vspace{-2pt}
\section{Models and evaluation}
\label{sec:models-evaluation}
\vspace{-2pt}

\vspace{-2pt}
\subsection{Evaluated models}
\label{sec:denoisers}
\vspace{-2pt}

Seven literature-sourced architectures are retrained from scratch. Models without explicit dynamic-time input are the deep denoising convolutional neural network (DnCNN)~\cite{zhang2017dncnn}, Fast and Flexible Denoising Network (FFDNet)~\cite{zhang2018ffdnet}, and residual encoder--decoder convolutional neural network (RED-CNN)~\cite{chen2017redcnn}, together with three-dimensional U-Net (3D U-Net)~\cite{cicek2016unet3d} and nnFormer with feature-wise linear modulation (nnFormer-FiLM)~\cite{zhou2023nnformer,perez2018film}. DnCNN, FFDNet, and RED-CNN operate on two-dimensional (2-D) slices; the latter two volumetric models aggregate spatial depth without treating the 22 time frames as an exchangeable spatial axis.

Temporal models are the Fast Deep Video Denoising Network (FastDVDnet)~\cite{tassano2020fastdvdnet} and bidirectional streaming video denoising (BSVD)~\cite{qi2022bsvd}. FastDVDnet retains the authors' mirror-index boundary rule and two-stage five-frame cascade, with only single-channel input/output adaptation. BSVD with time-and-duration conditioning (BSVD-TD) preserves the two-stage W-Net and bidirectional temporal shift structure and adds normalized frame midpoint and duration channels. \Cref{tab:model-context} summarizes the original tasks, benchmark inputs, temporal context, and task-specific adaptations of all seven models.

For every ratio, each architecture learns a direct mapping from that ratio's reconstructed synthetic sequence to the corresponding ratio=1 apparent-reference sequence. This design tests whether conclusions drawn from a synthetic training and test set agree with the behavior of the same trained models on real low-count acquisitions.

\begin{figure*}[t]
  \centering
  \includegraphics[width=0.98\textwidth]{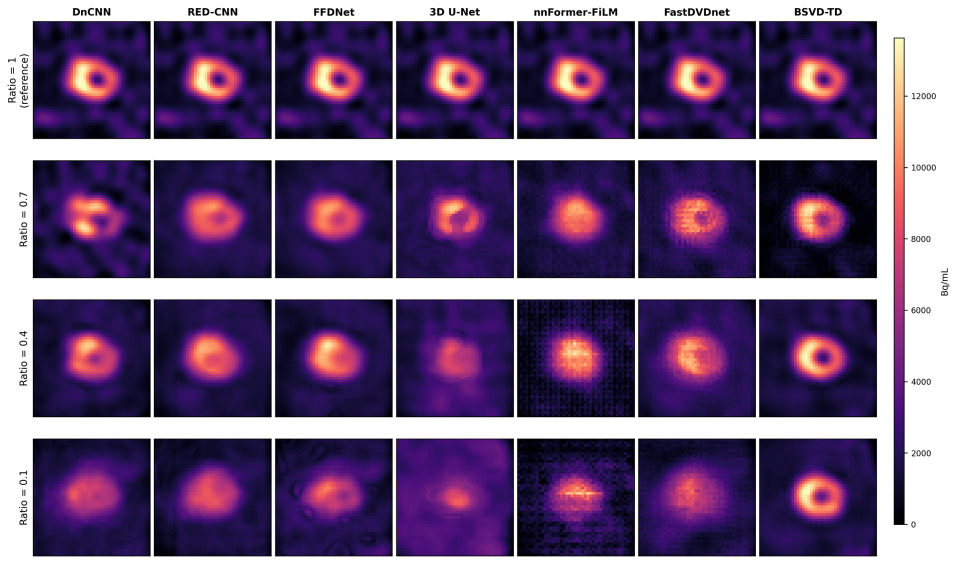}
  \caption{\textbf{Qualitative restoration comparison for one synthetic identity, REST phase, frame 21 (1-based), and axial slice.} Rows show ratio 1.0, 0.7, 0.4, and 0.1 outputs; columns show DnCNN, RED-CNN, FFDNet, 3D U-Net, nnFormer-FiLM, FastDVDnet, and BSVD-TD under the same display range.}
  \label{fig:model-grid}
  \vspace{1mm}
\end{figure*}

All architectures use the same 160/20/20 identity split, with REST/STRESS, all 22 frames, and every ratio grouped by identity. Separate checkpoints map ratios 0.1, 0.4, and 0.7 to ratio=1. Every input and target is divided by the same training-only 99.5th-percentile linear activity scale (50,421 Bq/mL), shared across identities, frames, ratios, and models without clipping; mean squared error (MSE) is then computed in this common normalized scale. Optimization uses Adam ($2\times10^{-4}$), while ReduceLROnPlateau halves the rate after three plateaus to a minimum of $10^{-6}$. Models are trained for up to 50 epochs. Validation \ensuremath{K_1} mean absolute error (MAE) is evaluated every two epochs, and all evaluated epochs are eligible for checkpoint selection. Early stopping is enabled only from epoch 20 and requires eight training epochs without improvement. For each model and ratio, we select the checkpoint that minimizes validation \ensuremath{K_1} MAE, keeping the synthetic test and real cohorts held out. \cref{fig:model-grid} shows the matched qualitative comparison.

\begin{table*}[t]
  \caption{\textbf{Literature origin and input context of the seven evaluated restoration models.}}
  \label{tab:model-context}
  \centering
  \footnotesize
  \renewcommand{\arraystretch}{0.92}
  \begin{tabularx}{\textwidth}{@{}p{0.13\textwidth}p{0.20\textwidth}p{0.18\textwidth}p{0.12\textwidth}X@{}}
    \toprule
    \textbf{Model} & \textbf{Original task} & \textbf{Benchmark input} & \textbf{Time context} & \textbf{Benchmark adaptation} \\
    \midrule
    DnCNN & Natural-image Gaussian denoising & 2-D slice & None & Single-channel, trained from scratch \\
    FFDNet & Blind Gaussian denoising & 2-D slice + noise level & None & Single-channel, ratio-specific training \\
    RED-CNN & Low-dose CT denoising & 2-D slice & None & Single-channel, trained from scratch \\
    3D U-Net & Volumetric medical segmentation & 3-D frame volume & None & Regression head for image restoration \\
    nnFormer-FiLM & 3-D segmentation + feature modulation & 3-D frame volume & None & FiLM-conditioned restoration head \\
    FastDVDnet & Video denoising & Mirrored five-frame window & Five frames & Only single-channel I/O adaptation \\
    BSVD-TD & Bidirectional streaming video denoising & Full 22-frame sequence & Bidirectional & Adds frame midpoint/duration channels \\
    \bottomrule
  \end{tabularx}
  \vspace{1mm}
\end{table*}

\vspace{-2pt}
\subsection{Benchmark task design and evaluation criteria}
\label{sec:endpoints}
\vspace{-2pt}

The benchmark must distinguish visible denoising from preservation of regional dynamics and fitted physiology. It must also test whether model-selection conclusions obtained from synthetic data transfer to independently reconstructed real data. For every model output, \ensuremath{\widehat C_P} normalized root-mean-square error (NRMSE) is measured in the connected central LV core and \ensuremath{\widehat C_{\mathrm{myo}}} NRMSE in myocardium. Image normalized mean-square error (NMSE) is the summed squared voxel error divided by the summed squared ratio=1 target intensity, whereas TAC NRMSE is the $\ell_2$ norm of the 22-frame curve error divided by that of the paired ratio=1 TAC. Apparent \ensuremath{\widehat K_1} (mL cm$^{-3}$ min$^{-1}$) and \ensuremath{\widehat k_2} (min$^{-1}$) are re-fitted from each output curve pair; frame boundaries are converted from seconds to minutes before fitting. Their references are re-fitted from the paired ratio=1 reconstruction, not the sampled source parameters. Pooled values are unweighted means over three ratios and both phases.

The primary cross-domain endpoint is model ordering. For each metric, lower error is better; ordering agreement is summarized by Spearman correlation, Kendall correlation, and the fraction of concordant pairs among all 21 pairs of seven models. Exact error magnitudes are also reported because a correct rank can coexist with clinically unhelpful errors. The unprocessed low-count baseline (B0) is retained as a descriptive reference outside the trained-model ranking. Its pooled synthetic/real image NMSE is 0.4078/0.5341, \ensuremath{\widehat C_P} NRMSE 0.2213/0.1939, \ensuremath{\widehat C_{\mathrm{myo}}} NRMSE 0.0476/0.0427, \ensuremath{K_1} MAE 0.1481/0.0929, and \ensuremath{k_2} MAE 0.0492/0.0293. \Cref{tab:pooled-errors,tab:rank-transfer} give the complete pooled errors and cross-domain ranking results.

\begin{figure*}[!t]
  \centering
  \includegraphics[width=0.94\textwidth]{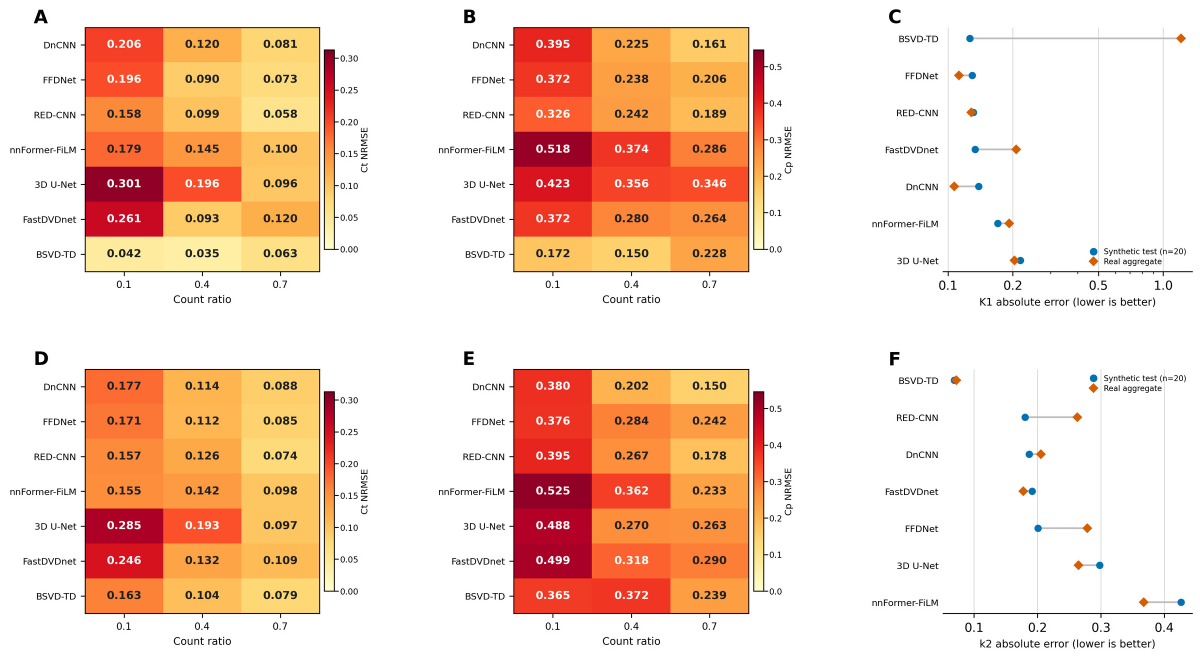}
  \caption{\textbf{DynaSPECT-Bench results.} (A) Synthetic-test image-derived myocardial \ensuremath{\widehat C_{\mathrm{myo}}} NRMSE; (B) synthetic-test LV-core \ensuremath{\widehat C_P} NRMSE; (C) pooled \ensuremath{K_1} absolute error; (D) external held-out \ensuremath{\widehat C_{\mathrm{myo}}} NRMSE; (E) external held-out \ensuremath{\widehat C_P} NRMSE; and (F) pooled \ensuremath{k_2} absolute error. Heatmaps average REST/STRESS at each ratio; paired endpoints average all ratios and phases. The artwork uses $C_T$ as a compact label for the measured myocardial TAC. Blue circles denote synthetic and orange diamonds real results; lower is better.}
  \label{fig:results}
\end{figure*}

\vspace{-4pt}
\section{Results}
\label{sec:results}

\begin{table*}[t]
  \caption{\textbf{Pooled errors over three low-count ratios and both phases (synthetic/real; lower is better).}}
  \label{tab:pooled-errors}
  \centering
  \scriptsize
  \renewcommand{\arraystretch}{0.78}
  \begin{tabular}{@{}lccccc@{}}
    \toprule
    \textbf{Model} & \textbf{Image NMSE} & \textbf{\ensuremath{\widehat C_P} NRMSE} & \textbf{\ensuremath{\widehat C_{\mathrm{myo}}} NRMSE} & \textbf{\ensuremath{K_1} MAE} & \textbf{\ensuremath{k_2} MAE} \\
    \midrule
    B0 (raw input) & 0.4078 / 0.5341 & 0.2213 / 0.1939 & 0.0476 / 0.0427 & 0.1481 / 0.0929 & 0.0492 / 0.0293 \\
    DnCNN & 0.1582 / 0.2237 & 0.2607 / 0.2440 & 0.1357 / 0.1265 & 0.1387 / 0.1070 & 0.1867 / 0.2056 \\
    FFDNet & 0.1417 / 0.2483 & 0.2720 / 0.3008 & 0.1194 / 0.1226 & 0.1293 / 0.1123 & 0.2006 / 0.2788 \\
    RED-CNN & 0.1323 / 0.2574 & 0.2521 / 0.2801 & 0.1051 / 0.1191 & 0.1310 / 0.1284 & 0.1804 / 0.2629 \\
    3D U-Net & 0.1767 / 0.2344 & 0.3748 / 0.3404 & 0.1975 / 0.1917 & 0.2166 / 0.2038 & 0.2982 / 0.2649 \\
    nnFormer-FiLM & 0.1426 / 0.2527 & 0.3927 / 0.3732 & 0.1411 / 0.1313 & 0.1704 / 0.1924 & 0.4264 / 0.3678 \\
    FastDVDnet & 0.1467 / 0.3618 & 0.3055 / 0.3692 & 0.1578 / 0.1623 & 0.1337 / 0.2073 & 0.1914 / 0.1775 \\
    BSVD-TD & 0.0982 / 0.2182 & 0.1830 / 0.3256 & 0.0466 / 0.1155 & 0.1262 / 1.2089 & 0.0689 / 0.0718 \\
    \bottomrule
  \end{tabular}
  \vspace{0.5mm}
\end{table*}

\begin{table*}[t]
  \caption{\textbf{Seven-model ranking agreement between the synthetic test set and the independent real evaluation set (higher is better).} B0 is excluded from rank correlations.}
  \label{tab:rank-transfer}
  \centering
  \scriptsize
  \renewcommand{\arraystretch}{0.78}
  \begin{tabular}{@{}lccc@{}}
    \toprule
    \textbf{Endpoint} & \textbf{Spearman $\rho$} & \textbf{Kendall $\tau$} & \textbf{Concordant model pairs} \\
    \midrule
    Image NMSE & 0.036 & 0.048 & 11/21 \\
    \ensuremath{C_P} NRMSE & 0.714 & 0.524 & 16/21 \\
    \ensuremath{\widehat C_{\mathrm{myo}}} NRMSE & 1.000 & 1.000 & 21/21 \\
    \ensuremath{K_1} MAE & -0.143 & -0.048 & 10/21 \\
    \ensuremath{k_2} MAE & 0.821 & 0.619 & 17/21 \\
    \bottomrule
  \end{tabular}
  \vspace{0.5mm}
\end{table*}

\vspace{-4pt}
\subsection{Models without explicit temporal input}
\label{sec:spatial-models}

The five models without explicit temporal input show that myocardial TAC behavior transfers more reliably than whole-image appearance. Their synthetic \ensuremath{\widehat C_{\mathrm{myo}}} ranking is RED-CNN, FFDNet, DnCNN, nnFormer-FiLM, and 3D U-Net; the real ranking is identical. Absolute \ensuremath{\widehat C_{\mathrm{myo}}} NRMSE differs modestly across domains---for example, RED-CNN is 0.1051 synthetic and 0.1191 real---but every pairwise model decision is preserved. This agreement concerns ordering among trained models, not improvement over B0: the B0 myocardial TAC NRMSE is already 0.0476 synthetic and 0.0427 real, lower than these five denoisers. The ratio-specific patterns are shown in \cref{fig:results}A,D.

\ensuremath{k_2} is broadly stable, with several small rank swaps. RED-CNN, DnCNN, and FFDNet form the leading synthetic group, while DnCNN leads the real group and RED-CNN remains competitive. nnFormer-FiLM is last in both domains. \ensuremath{K_1} produces a different top order: FFDNet is best synthetically (0.1293), whereas DnCNN is best on real data (0.1070). The top three remain close, and their separation from nnFormer-FiLM and 3D U-Net is more consistent than the exact ordering within that leading cluster. The pooled errors for all models are reported in \cref{tab:pooled-errors}, and the \ensuremath{K_1} and \ensuremath{k_2} domain contrasts appear in \cref{fig:results}C,F.

\vspace{-4pt}
\subsection{Models with explicit temporal input}
\label{sec:temporal-models}

BSVD-TD has the lowest \ensuremath{\widehat C_{\mathrm{myo}}} error of all seven models in both domains (0.0466 synthetic and 0.1155 real) and also the lowest \ensuremath{k_2} error (0.0689 and 0.0718). FastDVDnet is weaker for the myocardial TAC but remains second best for real \ensuremath{k_2} (0.1775). Temporal architectures can therefore exploit the smoother synthetic dynamics while retaining the real-domain ordering of the washout endpoint. These results appear in \cref{fig:results}A,D,F.

The same temporal models expose the \ensuremath{K_1} failure. BSVD-TD appears best synthetically at 0.1262 and has a real \ensuremath{K_1} MAE of \textbf{1.2089}, the worst result by a wide margin. FastDVDnet changes from 0.1337 synthetic to 0.2073 real. BSVD-TD still ranks first for \ensuremath{\widehat C_{\mathrm{myo}}} and \ensuremath{k_2}, locating the failure in the denoised early blood-pool samples and their altered \ensuremath{\widehat C_P}/\ensuremath{\widehat C_{\mathrm{myo}}} balance. Temporal smoothness alone provides an insufficient physiological constraint.

\vspace{-4pt}
\subsection{Consistency of model rankings between synthetic and real data}
\label{sec:rank-consistency}

Across all seven architectures, \ensuremath{\widehat C_{\mathrm{myo}}} preserves the complete model ordering between the synthetic and real domains (Spearman 1.000, Kendall 1.000, and \textbf{21/21} concordant pairs). \ensuremath{k_2} also transfers strongly (0.821, 0.619, and \textbf{17/21}), while \ensuremath{\widehat C_P} shows moderate agreement (0.714, 0.524, and 16/21). Whole-image NMSE is close to random ordering, and \ensuremath{K_1} is inconsistent across domains (Spearman -0.143, Kendall -0.048, and 10/21 concordant pairs). \Cref{tab:rank-transfer} separates these rank-transfer results from the absolute errors in \cref{tab:pooled-errors}; \cref{fig:results} visualizes the ratio-specific TAC errors and pooled kinetic errors.

\vspace{-4pt}
\section{Error analysis}
\label{sec:error-analysis}

\vspace{-4pt}
\subsection{Consistency information preserved by the benchmark}
\label{sec:transfer-behavior}

DynaSPECT-Bench shows exact \ensuremath{\widehat C_{\mathrm{myo}}} ordering and strong \ensuremath{k_2} agreement across 2-D, volumetric, transformer-conditioned, and temporal networks. B0 remains a strong quantitative reference: spatial averaging across myocardium cancels much of the zero-mean voxel noise, yielding myocardial TAC NRMSE of 0.0476 on synthetic data and 0.0427 on real data, together with the lowest real \ensuremath{K_1} MAE of 0.0929. Whole-image mean squared error (MSE) suppresses visible noise while introducing regional bias and temporal smoothing during the rapid first pass of \ensuremath{\widehat C_P}. These changes alter the \ensuremath{\widehat C_P}/\ensuremath{\widehat C_{\mathrm{myo}}} relation used by the nonlinear kinetic fit.

Whole-image rank agreement is close to random, whereas \ensuremath{\widehat C_{\mathrm{myo}}} is perfectly ordered and \ensuremath{k_2} is strongly ordered. Background texture, extracardiac uptake, and correction residuals occupy most voxels and can dominate image NMSE without determining the myocardial mean. A small error in the LV core can have little influence on image NMSE and a large influence on the input function. We report image quality, \ensuremath{\widehat C_P}, \ensuremath{\widehat C_{\mathrm{myo}}}, and apparent kinetic parameters as separate endpoints to preserve these distinct error pathways.

\vspace{-4pt}
\subsection{Early \texorpdfstring{$C_P$}{CP} and \texorpdfstring{$K_1$}{K1} error}
\label{sec:early-cp-k1}

\ensuremath{K_1} is fitted from early input delivery relative to myocardial uptake, so \ensuremath{\widehat C_P} NRMSE and curve smoothness alone do not determine its error. In development curve-swap analyses, the model-level synthetic--real \ensuremath{K_1} gap correlated most strongly with early \ensuremath{\widehat C_P}/\ensuremath{\widehat C_{\mathrm{myo}}} relative-gain mismatch (Spearman \textbf{0.857}), \ensuremath{\widehat C_P} early area-under-the-curve (AUC) error (0.821), \ensuremath{\widehat C_P} activity error (0.786), and \ensuremath{\widehat C_P} NRMSE (0.714); the correlation with myocardial TAC activity error was -0.107. Replacing only \ensuremath{\widehat C_P} and replacing only \ensuremath{\widehat C_{\mathrm{myo}}} frequently shifted \ensuremath{K_1} in opposite directions. Partial cancellation within the joint fit allows myocardial and marginal blood-pool metrics to improve while \ensuremath{K_1} worsens.

Synthetic low-count projections are independent Poisson realizations of a known activity model. Real low-count data arise through random event thinning from a full-count list-mode parent, followed by reconstruction with patient-specific attenuation and scatter corrections. Both acquisition paths can make individual pixels rise, fall, or disappear. Their patient-, frame-, and region-conditional covariance differs most strongly during the LV first pass. Quantitative SPECT studies identify attenuation, scatter, resolution, motion, and blood-related corrections as coupled error sources~\cite{wells2017spectmbf,dorbala2018guidelines,rosenthal1995quantitative}. A deterministic model trained on one thinned realization estimates a conditional mean; it cannot recover the particular early events removed from that realization. Supplementary Sections~S5--S6 describe the development strategies used to reduce the synthetic--real \ensuremath{K_1} discrepancy and the ten-repeat thinning experiment used to quantify its sampling component.

\vspace{-4pt}
\section{Data privacy}
\label{sec:data-privacy}

All clinical identities are de-identified, and real-data results are reported only as non-identifying aggregates. No real patient image is included in the manuscript figures or planned benchmark package. The study and planned data release have completed institutional ethics review. Following formal acceptance of this paper, we will make available the complete 200-identity synthetic benchmark, its simulation and reconstruction pipeline, and the seven-model training and evaluation code. Raw clinical data and private clinical derivatives will remain restricted.

\FloatBarrier
\vspace{-4pt}
\section{Conclusion}
\label{sec:conclusion}

DynaSPECT-Bench evaluates low-count dynamic SPECT restoration across images, regional TACs, and fitted kinetics. Across seven architectures, it reproduces real-data rankings exactly for \ensuremath{\widehat C_{\mathrm{myo}}} and strongly for \ensuremath{k_2}, but not for \ensuremath{\widehat C_P}-driven \ensuremath{K_1}. B0 shows that lower image NMSE can coincide with worse TAC or \ensuremath{K_1} preservation when training ignores \ensuremath{\widehat C_P}/\ensuremath{\widehat C_{\mathrm{myo}}} coupling. None of the development strategies transferred the \ensuremath{K_1} ranking; repeated thinning was most stable at ratio 0.7.

\section{LLM Usage}
\label{sec:llm-usage}

Large language models (LLMs) were used to aid in writing and polishing the manuscript. Specifically, we used ChatGPT 5.6 to refine language, improve readability, and ensure clarity in several sections. The model assisted with sentence rephrasing, grammar checking, and improving the overall flow of the text.

The authors take full responsibility for the manuscript content, including text generated or polished with LLM assistance. We have ensured that this text follows ethical guidelines and does not contribute to plagiarism or scientific misconduct.

{
  \small
  \setlength{\bibsep}{-1pt}
  \bibliographystyle{ieeenat_fullname}
  \bibliography{references}
}

\setcounter{section}{0}
\setcounter{figure}{0}
\setcounter{table}{0}
\setcounter{equation}{0}
\renewcommand{\thesection}{S\arabic{section}}
\renewcommand{\thefigure}{S\arabic{figure}}
\renewcommand{\thetable}{S\arabic{table}}
\renewcommand{\theequation}{S\arabic{equation}}
\newcommand{\chg}[1]{#1}
\newcommand{\chgblock}[1]{#1}
\newcommand{\chgcell}[1]{#1}
\section*{Supplementary Material}
\section{Scope and generated dataset}

This supplement reports the model training and evaluation settings, the BSVD time-and-duration comparison, development experiments for \ensuremath{K_1}, and the ten-repeat random-thinning analysis. Results derived from real data appear only as non-identifying aggregates.

\begin{figure*}[t]
  \centering
  \includegraphics[width=0.93\textwidth]{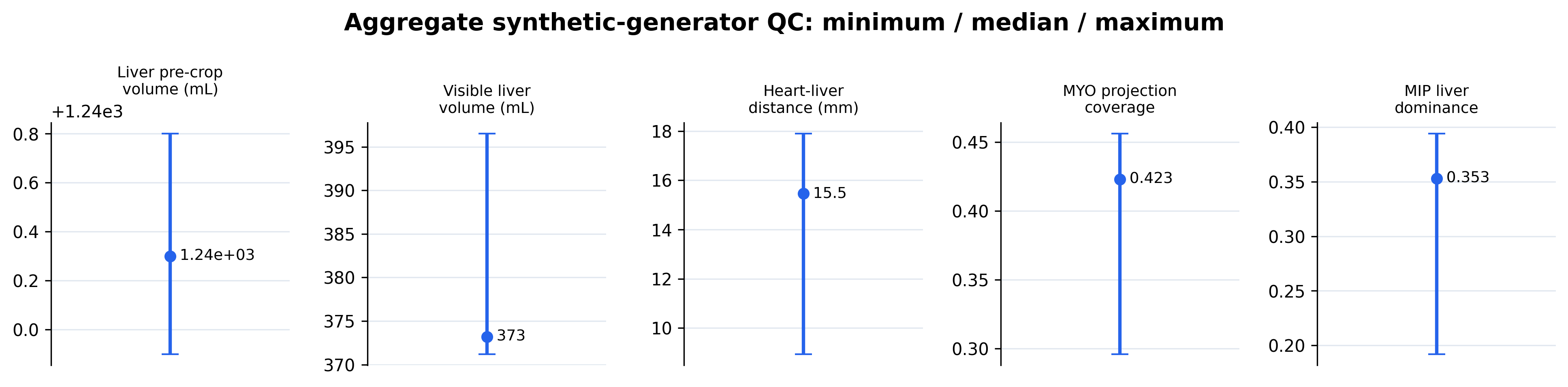}
  \caption{\textbf{Aggregate quality-control ranges for the synthetic generator.} All anatomy and projection criteria were satisfied.}
  \label{fig:supp-qc}
\end{figure*}

The generated dynamic single-photon emission computed tomography (SPECT) dataset contains 200 identities, 400 paired rest (REST) and pharmacologic-stress (STRESS) sessions, 1,600 ratio-specific sequences, and 22 frames per sequence. Each frame has $70\times70\times50$ voxels at 4-mm isotropic spacing. Generation required approximately 73.2 hours and produced 32.80 gibibytes (GiB). \Cref{fig:supp-qc} summarizes the aggregate generator quality-control ranges.

\section{Model training settings}

All seven published architectures use the same identity-level 160/20/20 synthetic split, ratio-1 supervision, fixed intensity normalization, and ratio-specific training runs. Parameter updates use only the training identities. Checkpoints are selected by apparent \ensuremath{K_1} mean absolute error (MAE) on the validation identities, and the synthetic test identities remain held out until model selection is complete. For every model, validation \ensuremath{K_1} is evaluated at epochs 2, 4, 6, and so on. Early stopping cannot terminate before epoch 20 and requires eight training epochs without improvement. This distinction allows the selected checkpoint to precede the earliest stopping epoch.

\section{Evaluation definitions}

For a low-count or denoised image sequence $I_r$ and its paired ratio-1 reconstruction $I_1$, image normalized mean-square error (NMSE) is $\sum (I_r-I_1)^2/\sum I_1^2$, with both sums taken over the same voxels and frames. The reported blood-pool and myocardial NRMSE values compare the reconstructed 22-point curves \ensuremath{\widehat C_p} and \ensuremath{\widehat C_{\mathrm{myo}}} with their paired ratio-1 curves. Apparent \ensuremath{\widehat K_1}, \ensuremath{\widehat k_2}, and \ensuremath{\widehat v_B} are re-fitted from each reconstructed curve pair. Their absolute errors use the parameters re-fitted from the paired ratio-1 reconstruction as references. Pooled scores are unweighted means over three low-count ratios and two phases. Lower values indicate better preservation for every reported metric.

\section{Effect of time and frame-duration conditioning in BSVD}

\begin{figure*}[t]
  \centering
  \includegraphics[width=0.88\textwidth]{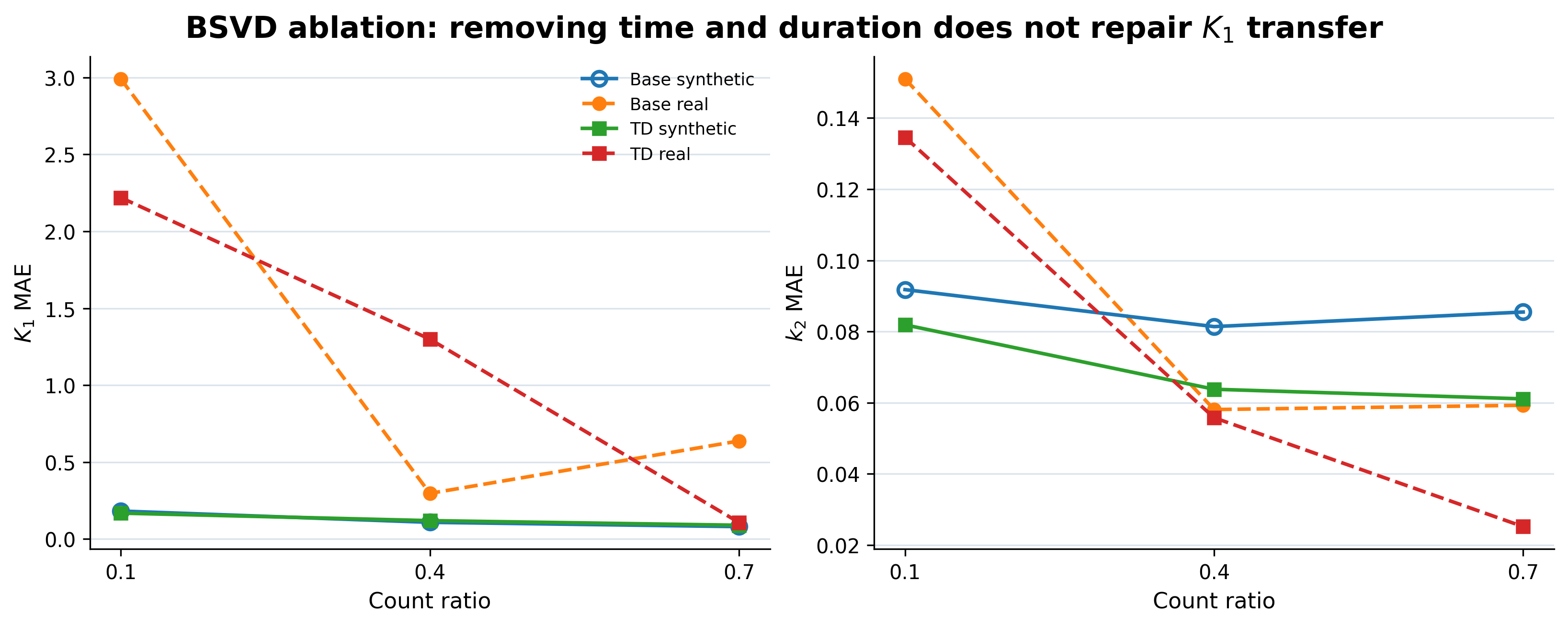}
  \caption{\textbf{BSVD time-and-duration conditioning comparison.} Both versions retain bidirectional temporal processing; they differ only in whether frame midpoint and duration replace two repeated grayscale channels.}
  \label{fig:supp-bsvd}
\end{figure*}

The comparison model is BSVD without time-and-duration conditioning; it still processes all 22 frames through the same bidirectional temporal-shift and buffering structure. Its four input channels contain the grayscale image repeated three times and a fixed ratio-specific sigma map. BSVD-TD instead uses grayscale, sigma, normalized frame midpoint, and normalized frame duration. Apart from these input channels, the two versions use the same data split, normalization, masks, two-stage 32/64/128 W-Net, mean-squared-error objective, optimizer, epoch budget, validation \ensuremath{K_1} checkpoint rule, and kinetic fitting. The model without time-and-duration conditioning obtains pooled synthetic/real \ensuremath{K_1} MAE of 0.1241/1.3087, compared with 0.1262/1.2089 for BSVD-TD. Ratio-specific results differ: time-and-duration conditioning helps real ratios 0.1 and 0.7 and increases error at ratio 0.4. Both variants retain a large real-domain \ensuremath{K_1} gap, as summarized in \cref{fig:supp-bsvd}.

\section{Development experiments for the \texorpdfstring{$K_1$}{K1} domain gap}
\label{sec:supp-development}

Five data-driven strategy families used the 29-identity development cohort with patient-level separation; a sixth preliminary physics experiment used ten synthetic identities and aggregate development references. The first strategy tested whether the synthetic--real \ensuremath{K_1} discrepancy arose mainly from image appearance and noise texture. For each development session, its measured ratio-1 \ensuremath{\widehat C_p} and \ensuremath{\widehat C_{\mathrm{myo}}} samples were assigned frame by frame to the complete LV and myocardial masks. Projection, Poisson sampling, 40-iteration maximum-likelihood expectation-maximization (MLEM), and Butterworth filtering then produced a heart-only ideal reconstruction. No curve fitting was used to construct this input, and activity outside the LV and myocardium was zero. The corresponding production reconstruction from the same session was the target. Patient-level counts were 20 for training, four for validation, and five for development evaluation. A residual ResUNet and Pix2Pix used paired supervision; CycleGAN used its adversarial cycle-consistency objective on the same two development domains~\cite{isola2017pix2pix,zhu2017cyclegan}. These are neural image-translation models, and the reported results come from the five-identity evaluation split after model selection. At ratio 0.1, residual mapping changed image NRMSE from 0.9485 to 0.9073, \ensuremath{\widehat C_p} NRMSE from 0.4581 to 0.3879, and \ensuremath{\widehat C_{\mathrm{myo}}} NRMSE from 0.2481 to 0.0889. \ensuremath{K_1} MAE increased from 0.1917 to 0.2387. Pix2Pix produced no stable advantage, and CycleGAN produced \ensuremath{K_1}/\ensuremath{k_2} MAE of 0.2125/0.1857.

The second strategy tested first-pass \ensuremath{\widehat C_p} integral and shape as direct training constraints. The mapper was a width-16 2.5-D residual ResUNet receiving three adjacent ideal slices and a normalized frame-midpoint channel; the paired production slice remained the image target. LV-core and myocardial masks were not network inputs. They were used only to extract differentiable mapped curves and evaluate regional losses against the paired real curves. An early-integral term covered the first ten frames (0--100 s), and a second variant added a scale-normalized \ensuremath{\widehat C_p}-shape loss. Curve-swap analysis associated \ensuremath{K_1} most strongly with the early \ensuremath{\widehat C_p} integral and associated \ensuremath{k_2} with normalized \ensuremath{\widehat C_p} shape. A post-hoc oracle alignment improved \ensuremath{K_1} by reading the paired real target session's early AUC. A new synthetic case has no paired real target at inference, so this oracle value cannot be supplied. The learnable alternatives used only the synthetic input at inference. Adding normalized \ensuremath{\widehat C_p}-shape loss to the early-integral objective reduced \ensuremath{k_2} error from 0.1498 to 0.1080; simultaneous myocardial-curve changes left the combined \ensuremath{K_1} criterion unmet. Additional blood-pool-focused temporal supervision produced \ensuremath{K_1}/\ensuremath{\widehat C_p}/\ensuremath{k_2} errors of 0.1795/0.4806/0.1379, and joint four-ratio blood-pool correction did not recover six-model ordering.

The third strategy confined adaptation to the heart and a 16-mm halo. Four-ratio, 22-frame ideal regional curves, frame timing, and ten summary geometry variables formed the inputs. The geometry variables were LV, myocardium, and halo fractions; three normalized heart-centroid coordinates; three normalized heart bounding-box dimensions; and the LV-core/LV fraction. Paired regional real/ideal log-gains and local halo residuals formed the targets. Development cross-validation reached \ensuremath{K_1} Spearman/Kendall of 0.833/0.778. The fitted regional transformation was then applied to all 200 synthetic identities before FFDNet, RED-CNN, and an internal ConvGRU-ResUNet prototype were retrained. The prototype combined a 2.5-D residual U-Net encoder--decoder with a ConvGRU bottleneck over the 22-frame sequence. Because it does not correspond to a published architecture and official implementation, it was used only for development screening and was excluded from the seven-model benchmark and its rankings. The three screening models' \ensuremath{K_1} Spearman changed from 1.000 on the original synthetic benchmark to -1.000 after transformation, with pairwise agreement changing from 1.000 to 0.000. Their \ensuremath{k_2} ordering remained concordant.

The fourth strategy modeled the real ratio-1-to-low-count change directly. Five-fold patient-level cross-fitting over all 29 development identities estimated a low-dimensional stochastic operator from the within-session residual $I_r/r-I_1$ and its regional, temporal, spatial, and cross-ratio statistics in LV, myocardium, and halo. Applying each fold-specific operator to the 200 synthetic ratio-1 sequences generated low-count inputs. The mean \ensuremath{K_1} behavior gap fell by 73.7\% in a three-model screen. Two of three model pairs agreed, and the bootstrap lower confidence bound remained below 0.5. The seven-model experiment produced \ensuremath{K_1} Spearman/Kendall of -0.321/-0.238 with 8/21 concordant pairs; \ensuremath{k_2} reached 0.964/0.905 with 20/21 concordant pairs.

The fifth strategy learned the real low-count-to-ratio-1 relationship directly at curve level. Phase, ratio, frame midpoint, frame duration, and ratio-1 regional activity summaries were inputs; same-session low-count-to-ratio-1 joint log-gains for \ensuremath{\widehat C_p} and \ensuremath{\widehat C_{\mathrm{myo}}} were targets. Five-fold patient-level cross-fitting used four folds to estimate model parameters and the remaining fold only for scoring, so every development identity was evaluated by a model that had not been fitted to that identity. Ratios 0.4 and 0.7 evaluated the clinically more plausible count reductions, while ratio 0.1 evaluated an extreme low-count condition. The conditional mean reduced output variance and over-smoothed the curves. The composite curve gap exceeded B0 by 112.9\% at ratio 0.4 and 137.5\% at ratio 0.7, so denoiser inference was not pursued.

The sixth strategy tested attenuation, scatter, and their MLEM coupling in a preliminary ten-identity physical experiment. One branch generated individualized attenuation maps from synthetic labels. A second branch aligned real-derived attenuation factors to synthetic anatomy. Both used the same view- and frame-dependent additive scatter model. Agreement was assessed against aggregate development distributions of image residuals, TACs, kinetic parameters, and spatial artifacts. The individualized maps over-attenuated the simplified surrounding anatomy, while the real-derived maps retained registration artifacts. Neither branch reproduced the target physical distributions sufficiently to justify denoiser training. \Cref{tab:supp-k1-lineage} summarizes the tested hypotheses, supervision, scopes, and results.

\begin{table*}[t]
\centering
\caption{\textbf{Development experiment scopes, hypotheses, supervision, and observed results.}}
\label{tab:supp-k1-lineage}
\resizebox{\textwidth}{!}{%
\begin{tabular}{>{\raggedright\arraybackslash}p{2.8cm}>{\raggedright\arraybackslash}p{2.7cm}>{\raggedright\arraybackslash}p{4.6cm}>{\raggedright\arraybackslash}p{4.8cm}}
\toprule
Method & Scope & Input and target & Observed result \\
\midrule
Image translation & 20/4/5\newline development split & Ideal heart-only reconstructions $\rightarrow$ paired production reconstructions & \ensuremath{\widehat C_{\mathrm{myo}}} improved; \ensuremath{K_1} worsened; adversarial losses added no stable gain \\
Blood-pool temporal losses & Same 20/4/5\newline development split & Three adjacent ideal slices and frame midpoint $\rightarrow$ production image; masks define regional losses & Shape loss improved \ensuremath{k_2}; learned \ensuremath{K_1} and myocardial criteria remained unmet \\
Heart-and-halo transformation & 29 development, then 200 synthetic & Ideal regional dynamics, timing, and ten geometry summaries $\rightarrow$ real/ideal gains and halo residuals & Development \ensuremath{K_1} rank improved; transfer reversed the three-model synthetic ordering \\
Stochastic degradation & Five-fold\newline 29-to-200 transfer & Real ratio-1-to-low-count residual statistics applied to synthetic ratio-1 images & Mean behavior gap decreased 73.7\%; uncertainty and full seven-model ordering remained unfavorable \\
Joint blood-pool/myocardial correction & Five-fold\newline 29-identity cross-fitting & Ratio-1 summaries and acquisition coordinates $\rightarrow$ same-session joint low-count/ratio-1 log-gains & Composite curve gap increased at ratios 0.4 and 0.7 \\
Attenuation/scatter physics & 10 synthetic identities & Synthetic activity and anatomy $\rightarrow$ aggregate real-development distributions & Over-attenuation and registration artifacts failed physical quality control \\
\bottomrule
\end{tabular}}
\end{table*}

\section{Ten-repeat stability analysis for the learned-degradation branch}
\label{sec:supp-repeat}

This secondary analysis extends the fourth strategy in \cref{sec:supp-development}, the learned low-count-degradation experiment. Seven architectures were trained in five cross-fitted branches on synthetic inputs produced by the learned degradation operator. Within each branch, 160 synthetic identities were used for denoiser training, 20 for validation and checkpoint selection, and a disjoint 20-identity set for synthetic comparison. The corresponding original ratio-1 reconstructions were the supervised labels. On the real side, each fold-specific checkpoint was applied without fine-tuning to the held-out development identities and their ten independently thinned low-count realizations. The full-count parent, masks, normalization, and kinetic-fitting code remained constant within each branch. Ratios 0.4 and 0.7 represented moderate count reductions, and ratio 0.1 represented an extreme low-count condition.

\begin{figure*}[t]
  \centering
  \includegraphics[width=0.91\textwidth]{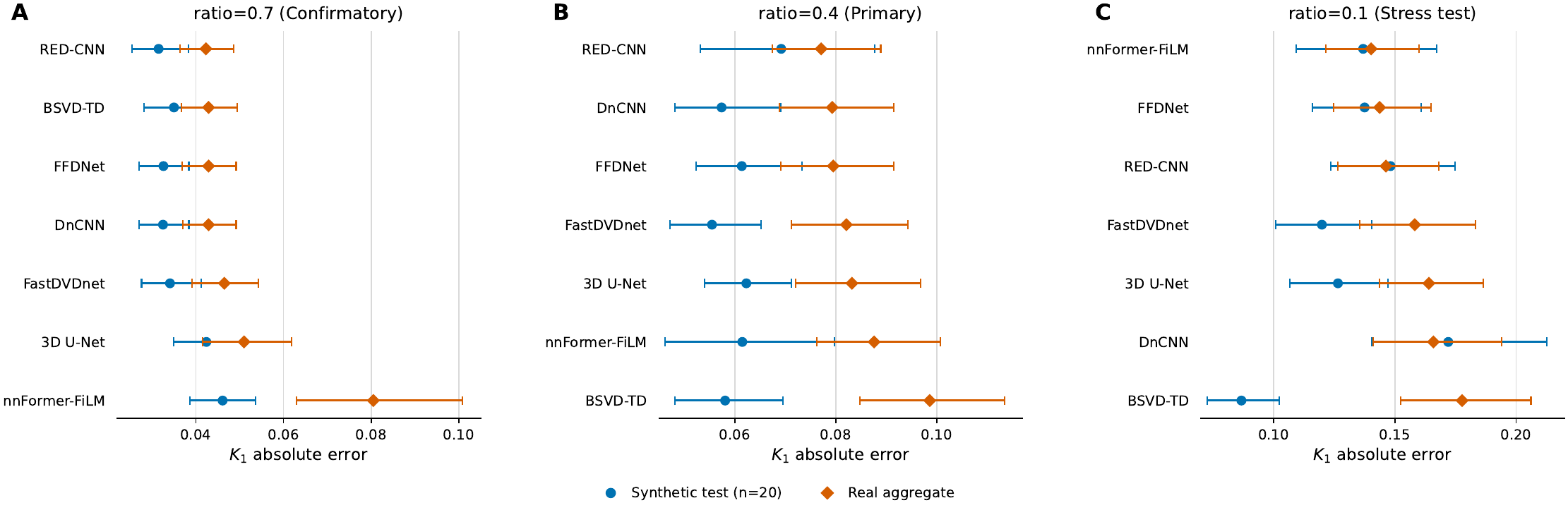}
  \caption{\textbf{\ensuremath{K_1} absolute error under ten-repeat real thinning compared with the learned-degradation synthetic set.} The synthetic side uses the fold-specific 20-identity comparison set; points show identity-level means and bars show 95\% confidence intervals.}
  \label{fig:supp-repeat}
\end{figure*}

At ratio 0.4, real-versus-synthetic \ensuremath{K_1} ordering had median Spearman -0.286 (95\% confidence interval (CI), -0.857 to 0.393), median Kendall -0.238 (-0.714 to 0.333), and pairwise direction agreement of 0.381; 15/21 real model pairs were statistically indistinguishable. Ratio 0.7 produced Spearman 0.750, Kendall 0.619, and pairwise agreement 0.810. Ratio 0.1 produced -0.357, -0.238, and 0.381. Complete seven-model rankings matched in 2/10, 2/10, and 0/10 repeat indices at ratios 0.4, 0.7, and 0.1. Repeated-realization means and confidence intervals reduce the influence of a single thinning draw, while the ratio-0.4 ordering remains uncertain. \Cref{fig:supp-repeat} shows the model-wise errors and confidence intervals; \cref{tab:supp-rank-stability,tab:supp-repeat-mae} provide the corresponding rank-stability and mean-error values.

\section{Interpretation of \texorpdfstring{$K_1$}{K1} and \texorpdfstring{$k_2$}{k2} transfer}

\ensuremath{K_1} is fitted from the relation between early \ensuremath{\widehat C_p} delivery and image-derived myocardial \ensuremath{\widehat C_{\mathrm{myo}}} uptake. Small model-specific changes in relative amplitude or early integral can dominate the coefficient. \ensuremath{k_2} depends strongly on the washout shape, whose model-specific distortion is more consistent between the current synthetic and real domains. High local sensitivity of \ensuremath{k_2} is compatible with stable cross-domain ordering when the direction of that distortion remains consistent.

\section{Reproducibility and reporting checklist}

\begin{itemize}
  \item Identity-level 160/20/20 split; ratios, phases, and frames remain grouped.
  \item Three low-count ratios are evaluated against the ratio-1.0 apparent reference.
  \item All primary failures are retained; held-out real results do not select checkpoints or losses.
  \item Only literature-sourced models enter the primary comparison.
  \item BSVD-TD is identified as an adaptation of BSVD.
  \item B0 is reported as an unlearned reference and excluded from model-rank correlation.
  \item Real results appear only as aggregates; manuscript images are synthetic.
  \item Repeated thinning uses fixed checkpoints and identity-level aggregation.
  \item Primary original-synthetic results and the secondary learned-degradation stability analysis are reported separately.
\end{itemize}

\begin{table*}[!t]
\centering
\caption{\textbf{Cross-domain \ensuremath{K_1} rank stability under ten-repeat thinning.}}
\label{tab:supp-rank-stability}
\resizebox{\textwidth}{!}{%
\begin{tabular}{lccccc}
\toprule
Ratio & Spearman median [95\% CI] & Kendall median [95\% CI] & Pairwise agreement [95\% CI] & Real indistinguishable & Exact-match rate \\
\midrule
0.4 & -0.286 [-0.857, 0.393] & -0.238 [-0.714, 0.333] & 0.381 [0.143, 0.667] & 15/21 & 0.2 \\
0.7 & 0.750 [0.393, 0.964] & 0.619 [0.238, 0.905] & 0.810 [0.619, 0.952] & 10/21 & 0.2 \\
0.1 & -0.357 [-0.679, 0.000] & -0.238 [-0.524, 0.048] & 0.381 [0.238, 0.524] & 9/21 & 0.0 \\
\bottomrule
\end{tabular}}
\vspace{12pt}

\centering
\caption{\textbf{Mean \ensuremath{K_1} absolute error in the learned-degradation stability analysis.} ``LD-syn.'' denotes the fold-specific learned-degradation synthetic comparison set.}
\label{tab:supp-repeat-mae}
\begin{tabular}{lrrrrrr}
\toprule
Model & 0.1 LD-syn. & 0.1 real & 0.4 LD-syn. & 0.4 real & 0.7 LD-syn. & 0.7 real \\
\midrule
DnCNN & 0.1720 & 0.1659 & 0.0574 & 0.0793 & 0.0325 & 0.0429 \\
FFDNet & 0.1375 & 0.1437 & 0.0614 & 0.0795 & 0.0326 & 0.0429 \\
RED-CNN & 0.1482 & 0.1463 & 0.0692 & 0.0771 & 0.0315 & 0.0423 \\
nnFormer-FiLM & 0.1369 & 0.1402 & 0.0615 & 0.0876 & 0.0461 & 0.0805 \\
3D U-Net & 0.1265 & 0.1640 & 0.0623 & 0.0832 & 0.0424 & 0.0510 \\
FastDVDnet & 0.1199 & 0.1582 & 0.0555 & 0.0821 & 0.0341 & 0.0465 \\
BSVD-TD & 0.0867 & 0.1777 & 0.0581 & 0.0986 & 0.0350 & 0.0429 \\
\bottomrule
\end{tabular}
\end{table*}

\FloatBarrier

\end{document}